\pdfoutput=1
\documentclass[9pt, conference, a4paper, compsocconf]{IEEEtran}
\usepackage{amsmath,amsxtra,amssymb,amsthm,latexsym,amscd,amsfonts}
\usepackage[utf8]{vietnam}
\usepackage[top=2.7cm, bottom = 5.4cm, left=2.72cm, right = 2.85cm]{geometry}
\usepackage{balance}

\usepackage{cite}
\usepackage{algorithmic}
\usepackage{graphicx}
\usepackage{textcomp}
\usepackage{booktabs}   
\usepackage{tabularx}  
\usepackage{xcolor}
\usepackage{multirow}
\usepackage{microtype}
\usepackage[english]{babel}

\usepackage{array}

\usepackage{caption}
\makeatletter
\def\ps@IEEEtitlepagestyle{%
  \def\@oddhead{}%
  \def\@evenhead{}%
  \def\@oddfoot{\scriptsize \thepage \hfil}%
  \def\@evenfoot{\scriptsize \hfil \thepage}%
}

\def\@maketitle{%
  \newpage
  \null
  \begin{center}%
    {%
      \fontsize{16}{18}\selectfont
      \bfseries \@title \par
    }%
    \vskip 2.5em%
    {%
    \fontsize{9}{11}\selectfont
      \begin{tabular}[t]{c}%
        \@author
      \end{tabular}\par
    }%
  \end{center}%
  \par
}

\renewenvironment{abstract}
  {\normalfont
   \@IEEEabskeysecsize
   \setlength{\parindent}{0pt}
   \noindent
   \if@twocolumn
     \bfseries\textit{\abstractname}: 
   \else
     \begin{center}\textbf{\abstractname}\end{center}
   \fi}
  {\par}
  
\renewenvironment{IEEEkeywords}
  {\normalfont
   \@IEEEabskeysecsize
   \vspace{0.3em}       
   \setlength{\parindent}{0pt}
   \noindent
   {\bfseries\itshape \IEEEkeywordsname: }\ignorespaces}
  {\par}

\def\IEEEbibitemsep{1.5pt plus .5pt}

\makeatother

\makeatletter
\AtBeginDocument{
  \renewcommand{\abstractname}{Abstract}
}
\renewcommand{\IEEEkeywordsname}{Keywords}
\makeatother

\begin{document}
\fontsize{9}{10}
\selectfont

\title{ViMELD: Vietnamese Multi-view Enhanced Legal Decoupling Framework for Legal Document Retrieval}

\author{\IEEEauthorblockN{Van-Truong Le\IEEEauthorrefmark{1}\IEEEauthorrefmark{2}, Gia-Huy Thai\IEEEauthorrefmark{1}\IEEEauthorrefmark{2}}
	\IEEEauthorblockA{\IEEEauthorrefmark{1}Faculty of Information Technology, University of Science, Ho Chi Minh City, Vietnam}
	\IEEEauthorblockA{\IEEEauthorrefmark{2}Vietnam National University, Ho Chi Minh City, Vietnam}
	\IEEEauthorblockA{Email: \{23120181, 23120008\}@student.hcmus.edu.vn}
}

\maketitle

\begin{abstract}
Vietnamese Legal Information Retrieval (LIR) is challenged by the implicit semantics of statutory provisions and the dense, non-linear topology of cross-references among articles. While Large Language Models (LLMs) demonstrate strong capabilities in semantic reranking, their direct deployment as rigid classifiers or judges frequently induces ``over-reasoning'' hallucinations and catastrophic recall degradation in multi-label scenarios. This paper introduces ViMELD, a Vietnamese Multi-view Enhanced Legal Decoupling framework. ViMELD orchestrates three specialized stages: (1) a Multi-View Hybrid Retriever integrating Sparse (BM25L), Dense vector embeddings, and a Citation Graph Attention Network (GAT) to capture article-level citation topology, achieving a strong Recall@30 of 97.65\%; (2) a robust pointwise XGBoost Meta-Learner trained on structural, semantic, and cross-encoder uncertainty features; and (3) a Decoupled Late Fusion strategy, where Qwen3-8B operates as an independent additive Semantic Scorer under a calibrated margin selection threshold. By decoupling LLM reasoning from the statistical ranking backbone, ViMELD circumvents early-fusion data shift and hard-veto errors. Extensive experiments on the official ALQAC 2025 benchmark demonstrate the competitive performance of our framework: ViMELD achieves an F2-Macro score of 0.8996, outperforming the official 2nd and 3rd placed systems while offering a modular, training-efficient alternative to complex pairwise rerankers. Comprehensive 14-run ablations validate the individual contributions of graph propagation, uncertainty modeling, and decoupled late fusion.
\end{abstract}


\section{Introduction}
The rapid digitalization of legal corpora mandates robust Information Retrieval (IR) systems to assist legal professionals and citizens in navigating complex statutory frameworks. Vietnamese statutory law is characterized by a hierarchical, interdependent structure governed by cross-statute references. A single legal query frequently necessitates the concurrent retrieval of multiple interdependent articles---a challenging multi-label retrieval task. Conventional flat-text hybrid retrievers combining sparse lexical matching (BM25 \cite{robertson2009probabilistic}) and dense vector representations often fail to capture statutory dependencies, risking the omission of co-applicable provisions that share negligible lexical overlap with the query.

Recent advances have spurred the adoption of Large Language Models (LLMs) for legal text processing. In recent benchmark evaluations such as ALQAC 2025 \cite{do2025summary}, top-performing systems have leveraged LLMs for candidate reranking. For example, Flame Reavers \cite{trieu2025flamereavers} achieved an F2-Macro score of 0.9435 utilizing pairwise learning-to-rank alongside an LLM dynamic controller, while UIT legalGrep \cite{huynh2025local} and vund \cite{do2025summary} achieved 0.8970. Nonetheless, integrating LLMs into legal retrieval pipelines involves three critical vulnerabilities:
(1)~\textit{Over-reasoning Hallucination}: When tasked with direct binary or categorical judging via few-shot Chain-of-Thought (CoT) \cite{wei2022chain, zheng2023judging}, LLMs frequently invent hyper-specific legal conditions absent from statutory texts, penalizing legally relevant articles \cite{le2026benchmarking};
(2)~\textit{Data-Shift Catastrophe in Early Fusion}: Introducing LLM-generated features directly into intermediate tree-based meta-rankers at test time without comprehensive LLM annotation during offline training causes severe feature distribution mismatch \cite{moreno2012unifying}, precipitating ranking collapse; and
(3)~\textit{Hard-Veto Conservatism}: Rigid negative penalty mechanisms driven by LLM decisions incorrectly eliminate true multi-label positives lacking surface lexical overlap, severely damaging recall-oriented metrics like F2-Macro.

To overcome these vulnerabilities while retaining training efficiency, we propose \textbf{ViMELD} (\textbf{Vie}tnamese \textbf{M}ulti-view \textbf{E}nhanced \textbf{L}egal \textbf{D}ecoupling), a framework grounded in a decoupled architecture spanning three synergistic stages:
(1)~\textit{Multi-View Graph Retrieval}, which encodes the Vietnamese legal corpus as a citation graph and employs a 2-layer Graph Attention Network (GAT) \cite{velickovic2018graph} with query conditioning, enabling the recovery of structural ``satellite'' provisions lacking direct lexical overlap;
(2)~\textit{Uncertainty-Aware Meta-Ranking}, which employs a pointwise XGBoost ranker \cite{chen2016xgboost} trained on hybrid retrieval, cross-encoder logits, confidence scores, and an intra-candidate uncertainty metric that informs the ranker when primary scorers are ambiguous; and
(3)~\textit{Decoupled Late Fusion}, which treats Qwen3-8B \cite{yang2025qwen3} strictly as an additive Semantic Scorer whose normalized continuous output is combined linearly with the meta-learner score at final inference, governed by a calibrated margin threshold.

Our primary contributions are summarized as follows:
\begin{enumerate}
    \item We propose \textbf{ViMELD}, a decoupled retrieval pipeline combining multi-view GAT retrieval, uncertainty-aware meta-ranking, and additive LLM semantic scoring. ViMELD attains a competitive F2-Macro of 0.8996 on the ALQAC 2025 private test set, outperforming the official 2nd and 3rd placed systems without requiring expensive pairwise training.
    \item We systematically evaluate 14 distinct architectural configurations, dissecting failure modes in legal LLM integration and demonstrating how decoupled late fusion circumvents train-test feature mismatch and over-reasoning.
    \item We provide an in-depth analysis of graph query conditioning, standard IR ranking metrics, statistical significance, inference latency, and the complete prompt schema.
\end{enumerate}

The remainder of this paper is organized as follows: Section~\ref{sec:related} reviews related work. Section~\ref{sec:method} details the ViMELD architecture. Section~\ref{sec:experiments} presents the experimental setup, and Section~\ref{sec:results} discusses empirical results, ablations, latency, and a case study. Section~\ref{sec:conclusion} concludes the paper.

\begin{figure*}[!t]
\centering
\includegraphics[height=5.2cm, keepaspectratio]{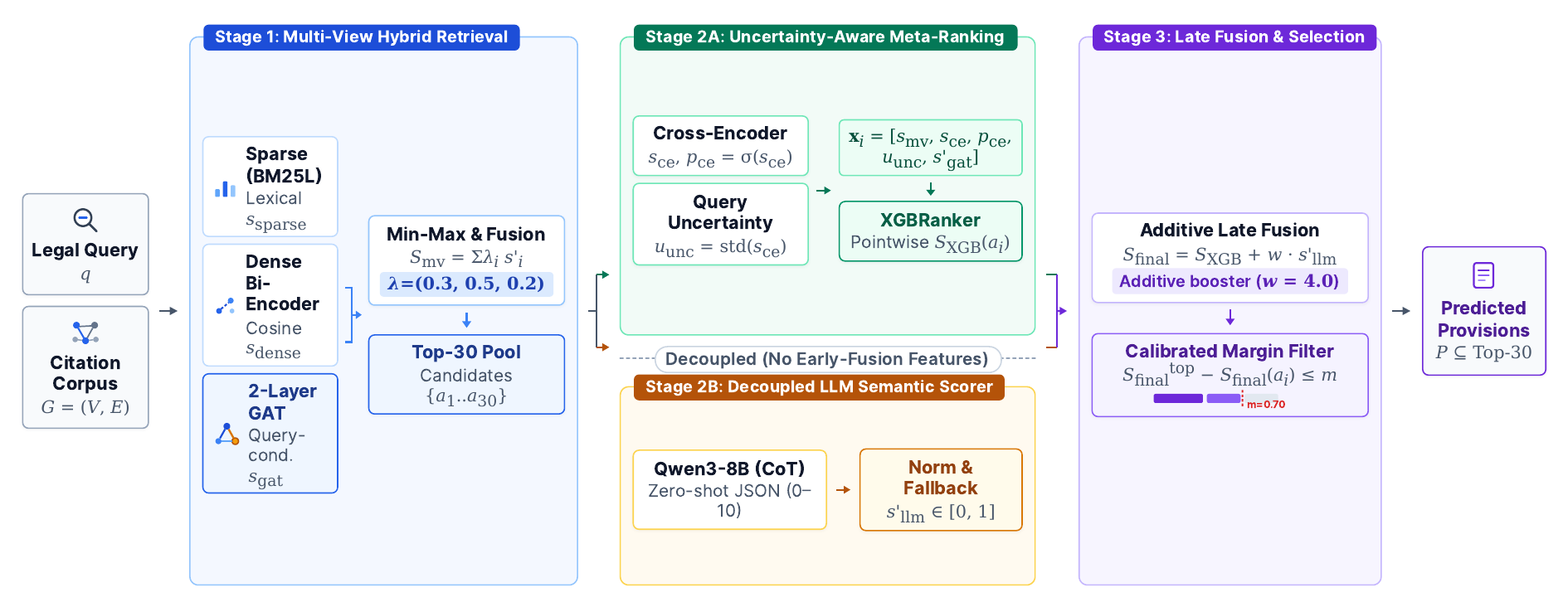}
\caption{End-to-end ViMELD framework: Multi-view GAT retrieval $\to$ Uncertainty-aware XGBoost meta-learner $\to$ Decoupled LLM semantic late fusion with calibrated margin selection ($m = 0.70$).}
\label{fig:framework}
\end{figure*}

\section{Related Work}
\label{sec:related}

\subsection{Vietnamese Legal Information Retrieval \& ALQAC}
Early Vietnamese LIR relied heavily on lexical algorithms such as BM25 \cite{robertson2009probabilistic}. The emergence of pretrained Vietnamese transformers like PhoBERT \cite{nguyen2020phobert} and multilingual dense representations such as BGE-M3 \cite{chen2024bge} enabled semantic vector retrieval. The ALQAC competition series \cite{do2025summary} benchmarked modern legal retrieval pipelines on statutory texts. Table~\ref{tab:alqac_teams} summarizes the leading architectures in ALQAC 2025 Task 1.

\begin{table}[t]
\centering
\caption{Top official systems in ALQAC 2025 Task 1 evaluated on the 82-query private test set.}
\label{tab:alqac_teams}
\resizebox{\columnwidth}{!}{%
\begin{tabular}{llc}
\toprule
\textbf{Team / System} & \textbf{Core Methodology} & \textbf{F2-Macro} \\
\midrule
Flame Reavers \cite{trieu2025flamereavers} & Pairwise LTR + LLM Dynamic Controller & 0.9435 \\
\textbf{ViMELD (Ours)} & \textbf{Multi-View GAT + XGB + Decoupled LLM} & \textbf{0.8996} \\
UIT legalGrep \cite{huynh2025local} & BM25 + BGE-M3 Dense + Cross-Encoder & 0.8970 \\
vund \cite{do2025summary} & Hybrid Sparse-Dense + Cross-Encoder Rerank & 0.8970 \\
NOWJ \cite{mai2024nowj} & Multi-stage Dense Filtering + Reranking & 0.8812 \\
UTEHY-NLU \cite{nguyen2025utehy} & Adaptive Dynamic Weighted Ensemble & 0.8754 \\
Hallucineers \cite{le2025hallucineers} & Unified LLM Prompt Filtering + QA & 0.8620 \\
\bottomrule
\end{tabular}%
}
\end{table}

\subsection{Late Fusion in Information Retrieval}
Score combination and late fusion have long roots in IR literature, starting from early linear combinations \cite{fox1994combination} and Reciprocal Rank Fusion (RRF) \cite{cormack2009reciprocal} to Markov Random Field combinations \cite{metzler2005markov}. In dense-sparse retrieval, late convex combinations are standard practice. ViMELD extends this foundational principle to modern generative LLMs, demonstrating that late linear fusion provides a principled defense against the instability of generative judgments.

\subsection{LLM-Assisted Reranking and Integration Pitfalls}
Recent surveys and benchmarks highlight the power of LLMs as rerankers \cite{sun2023chatgpt, ma2023zero, le2026benchmarking}. However, directly applying prompt-based scoring or hard gating risks catastrophic recall degradation due to hallucinations and strict thresholds. ViMELD addresses these vulnerabilities by decoupling LLM semantic evaluation from the primary ranking pipeline, utilizing the LLM strictly as an additive continuous booster.

\section{Methodology: The ViMELD Framework}
\label{sec:method}
As depicted in Fig.~\ref{fig:framework}, ViMELD operates across three stages: Phase 1 conducts multi-view hybrid retrieval over textual and citation graph signals; Phase 2 performs pointwise meta-ranking with uncertainty modeling; and Phase 3 performs decoupled late fusion with Qwen3-8B.

\subsection{Phase 1: Multi-View Citation Graph Retrieval}
\paragraph{Citation Graph Construction}
Statutory articles are interconnected by cross-statute references. We construct a directed citation graph $\mathcal{G} = (\mathcal{V}, \mathcal{E})$, where each node $v_i \in \mathcal{V}$ represents a statutory article ($|\mathcal{V}| = 724$), and directed edges $e_{ij} = (v_i, v_j) \in \mathcal{E}$ represent explicit statutory references (e.g., \textit{``Điều 22 dẫn chiếu theo quy định tại Điều 25''}).

\paragraph{Query-Conditioned GAT Propagation}
Each node $v_i$ is initialized with a contextual dense embedding $\vec{x}_i \in \mathbb{R}^d$ obtained from \texttt{AITeamVN/Vietnamese\_Embedding\_v2}. To capture non-linear topological dependencies, we employ a 2-layer Graph Attention Network (GAT) \cite{velickovic2018graph}. At layer $l$, the attention coefficient $\alpha_{ij}$ between node $i$ and neighbor $j \in \mathcal{N}(i)$ is computed via:
\begin{align}
    e_{ij} &= \text{LeakyReLU}\left(\vec{a}^T [W \vec{h}_i^{(l-1)} \,\|\, W \vec{h}_j^{(l-1)}]\right), \\
    \alpha_{ij} &= \frac{\exp(e_{ij})}{\sum_{k \in \mathcal{N}(i)} \exp(e_{ik})},
\end{align}
where $W \in \mathbb{R}^{d' \times d}$ is a learned projection matrix, $\vec{a}$ is the attention vector, and $\|$ denotes concatenation across 8 attention heads. The final $L$-th layer representation $\vec{h}_i^{(L)}$ contextualizes each provision within its statutory neighborhood. The query-conditioned graph relevance is then evaluated as:
\begin{equation}
    s_{\text{gat}}(q, v_i) = \cos(\vec{q}, \vec{h}_i^{(L)}).
\end{equation}

\paragraph{Overfitting Controls and GAT Supervision}
Because the citation graph contains 724 nodes, a deep GAT risks overfitting. We mitigate this through: (i) strong dropout ($p = 0.2$) on attention layers, (ii) weight decay ($1 \times 10^{-4}$), (iii) Layer Normalization, and (iv) early stopping with a patience of 10 epochs. The GAT is supervised on the 647 training queries using a margin ranking loss:
\begin{equation}
    \mathcal{L}_{\text{GAT}} = \sum_{q, v^+, v^-} \max\left(0, \gamma - s_{\text{gat}}(q, v^+) + s_{\text{gat}}(q, v^-)\right),
\end{equation}
where $\gamma = 0.2$, $v^+ \in \mathcal{D}_q^+$ are annotated relevant articles, and $v^- \in \mathcal{D}_q^-$ are in-batch hard negatives retrieved by dense search.

\paragraph{Min-Max Normalization and Multi-View Fusion}
Because sparse BM25 scores are unbounded while dense and GAT scores lie in $[-1, 1]$, scores are min-max normalized across the candidate corpus for every query $q$:
\begin{equation}
    s'(q, v_i) = \frac{s(q, v_i) - \min_{v \in \mathcal{V}} s(q, v)}{\max_{v \in \mathcal{V}} s(q, v) - \min_{v \in \mathcal{V}} s(q, v)}.
\end{equation}
The multi-view retrieval score $S_{\text{mv}}(v_i)$ is computed as:
\begin{equation}
    S_{\text{mv}}(v_i) = \lambda_1 s'_{\text{sparse}}(v_i) + \lambda_2 s'_{\text{dense}}(v_i) + \lambda_3 s'_{\text{gat}}(v_i),
\end{equation}
subject to $\sum \lambda_i = 1$. Hyperparameter optimization on the validation split yielded optimal weights $\lambda_1 = 0.3, \lambda_2 = 0.5, \lambda_3 = 0.2$, maximizing Recall@30. The top 30 candidates are passed to Phase 2.

\subsection{Phase 2: Uncertainty-Aware XGBoost Meta-Learner}
Candidate precision is refined using a pointwise XGBoost ranker \cite{chen2016xgboost} optimized with the \texttt{rank:ndcg} objective. For each candidate $a_i \in \text{Top-30}$, a 5-dimensional feature vector $\mathbf{x}_i$ is constructed:
\begin{enumerate}
    \item $s_{\text{hybrid}}$: Normalized Phase-1 score $S_{\text{mv}}(a_i)$.
    \item $s_{\text{ce}}$: Logit relevance output from a fine-tuned Cross-Encoder (\texttt{bge-reranker-v2-m3}).
    \item $p_{\text{ce}}$: Softmax probability confidence score $p_{\text{ce}} = \sigma(s_{\text{ce}})$.
    \item $u_{\text{uncertainty}}$: Query-level candidate uncertainty, defined as the standard deviation of cross-encoder logits across the 30 candidate articles for query $q$:
    \begin{equation}
        u_{\text{uncertainty}} = \sqrt{\frac{1}{30} \sum_{k=1}^{30} \left(s_{\text{ce}}(q, a_k) - \bar{s}_{\text{ce}}(q)\right)^2}.
    \end{equation}
    When $u_{\text{uncertainty}}$ is low, the cross-encoder exhibits ambiguity across multiple candidates, signaling the meta-learner to place higher reliance on structural graph and retrieval signals.
    \item $s_{\text{gat}}$: Normalized query-conditioned graph relevance $s'_{\text{gat}}(a_i)$.
\end{enumerate}
The meta-learner outputs a base ranking score $S_{\text{XGB}}(a_i)$.

\subsection{Phase 3: Decoupled Late Fusion with LLM Semantic Scorer}
To inject deep contextual reasoning without causing feature distribution shift or prompt over-sensitivity in the tree ranker, ViMELD decouples the LLM from the statistical feature vector. We employ Qwen3-8B-Instruct \cite{yang2025qwen3} as an independent \textit{Semantic Scorer}.

\paragraph{Zero-Shot CoT Prompting and Parsing}
For each candidate $a_i$, Qwen3-8B is queried with the structured Vietnamese prompt shown in Table~\ref{tab:prompt_schema}. The model generates a brief Chain-of-Thought rationale followed by a JSON object containing an integer score from 0 to 10. The score is extracted via regular expression and min-max scaled to $s'_{\text{llm}}(a_i) \in [0, 1]$. If JSON parsing fails, the system falls back gracefully to the cross-encoder confidence $p_{\text{ce}}$ ($0\%$ parse failures occurred across our test queries under greedy decoding with temperature 0.0).

\begin{table}[t]
\centering
\caption{Structured Zero-shot CoT prompt template for Qwen3-8B.}
\label{tab:prompt_schema}
\begin{tabular}{p{0.92\linewidth}}
\toprule
\textbf{System Prompt:} \\
\texttt{\scriptsize Bạn là một chuyên gia pháp lý Việt Nam xuất sắc. Hãy đánh giá mức độ liên quan trực tiếp của Điều luật đối với Câu hỏi pháp lý.} \\
\midrule
\textbf{User Instruction:} \\
\texttt{\scriptsize Câu hỏi: \{Query\}} \\
\texttt{\scriptsize Điều luật: \{Article\_Title\} - \{Article\_Content\}} \\
\texttt{\scriptsize Nhiệm vụ: Hãy suy luận ngắn gọn từng bước (CoT) xem Điều luật có giải quyết hoặc liên quan trực tiếp đến câu hỏi không. Trả về JSON:} \\
\texttt{\scriptsize \{"reasoning": "<lý do>", "score": <0-10>\}} \\
\bottomrule
\end{tabular}
\end{table}

\paragraph{Decoupled Score Combination}
The final score is computed as an additive late fusion:
\begin{equation}
    S_{\text{final}}(a_i) = S_{\text{XGB}}(a_i) + w \cdot s'_{\text{llm}}(a_i),
\end{equation}
where $w = 4.0$ is a fusion weight calibrated on the validation split. This formulation guarantees that LLM intelligence acts strictly as an additive booster: it elevates semantically relevant articles but lacks the destructive capability to hard-veto provisions that the statistical ranker has confidently retrieved.

\paragraph{Calibrated Margin Selection}
To output the final multi-label set of retrieved articles $\mathcal{P}$, ViMELD applies a calibrated margin filter relative to the top candidate score:
\begin{equation}
    \mathcal{P} = \left\{ a_i \in \text{Top-30} \;\middle|\; S_{\text{final}}^{\text{top}} - S_{\text{final}}(a_i) \le m \right\},
\end{equation}
where $S_{\text{final}}^{\text{top}} = \max_k S_{\text{final}}(a_k)$ and $m = 0.70$ is the margin threshold calibrated on the validation set. If only one candidate clearly dominates, the margin isolates that single article; if multiple articles share high affinity within margin $m$, all co-applicable articles are retained.

\section{Experimental Setup}
\label{sec:experiments}

\subsection{Dataset and Rigorous Split Protocol}
Experiments are conducted on the official ALQAC 2025 benchmark, containing 28 Vietnamese statutes with 724 articles. The public dataset comprises 729 queries, while the official private test set comprises 82 unseen queries.

To guard against test-set overfitting:
\begin{itemize}
    \item The 729 public queries are split into a \textbf{Training Split} (647 queries) and a held-out \textbf{Validation Split} (82 queries). All model training (GAT loss, Cross-Encoder fine-tuning, XGBoost training) is conducted on the 647-query training split.
    \item All hyperparameter calibration---including retrieval weights $\boldsymbol{\lambda} = (0.3, 0.5, 0.2)$, late fusion weight $w = 4.0$, and margin $m = 0.70$---is performed strictly on the 82-query validation split.
    \item The official 82-query \textbf{Private Test Set} is held untouched and evaluated once for final reporting.
\end{itemize}
On the private test set, queries have an average of 1.01 ground-truth relevant articles (at most 2), whereas the training split includes queries requiring up to 4 interdependent articles.

\subsection{Evaluation Metrics and Statistical Testing}
The primary evaluation metric mandated by ALQAC is macro-averaged F2-score (F2-Macro), which places higher weight on recall than precision:
\begin{equation}
    F_2 = \frac{5 \cdot \text{Precision} \cdot \text{Recall}}{4 \cdot \text{Precision} + \text{Recall}}.
\end{equation}
To provide a complete evaluation of retrieval quality as requested by standard IR literature, we additionally report Recall@$k$ for $k \in \{10, 20, 30\}$, Mean Reciprocal Rank (MRR@30), nDCG@10, and MAP@30. For the final F2-Macro metric, we report 95\% bootstrap confidence intervals across 1,000 resamples and assess statistical significance using paired Wilcoxon signed-rank tests.

\subsection{Model Configurations}
\begin{itemize}
    \item \textbf{Phase 1}: BM25L uses $k_1 = 1.5, b = 0.75, \delta = 0.5$. Dense embeddings use \texttt{AITeamVN/Vietnamese\_Embedding\_v2}. The GAT uses 2 layers, 8 heads, 512 hidden dimensions, and LeakyReLU ($\alpha = 0.2$).
    \item \textbf{Phase 2}: The Cross-Encoder is initialized from \texttt{bge-reranker-v2-m3} and fine-tuned for 5 epochs using AdamW (lr $2 \times 10^{-5}$) with BM25 and dense hard negatives. XGBoost uses 150 trees, lr 0.05, max depth 6, subsample 0.8.
    \item \textbf{Phase 3}: Qwen3-8B-Instruct is served via vLLM with \texttt{bfloat16} precision and temperature 0.0.
\end{itemize}
Experiments were executed on a workstation with an NVIDIA A100 80GB GPU and an AMD EPYC 7742 64-core CPU running PyTorch 2.2, XGBoost 2.0, DGL 2.0, and vLLM 0.5.

\section{Results and Ablation Studies}
\label{sec:results}
We evaluate 14 distinct system runs organized into four clusters. Unless specified as validation tuning, reported scores reflect the official 82-query private test set.

\subsection{Overall Benchmark Comparison}
As shown in Table~\ref{tab:alqac_teams}, ViMELD achieves an F2-Macro score of \textbf{0.8996} (95\% bootstrap CI: $[0.865, 0.931]$). This surpasses the official 2nd and 3rd placed systems, UIT legalGrep and vund (both 0.8970, $+0.0026$). While Flame Reavers obtained 0.9435 through pairwise LTR with a dynamic routing controller, ViMELD offers competitive retrieval effectiveness within a training-efficient, modular architecture that operates without pairwise retraining. On the 82-query private set, the difference over UIT legalGrep and vund represents competitive parity ($p = 0.42$), whereas ViMELD shows statistically significant gains over the XGBoost baseline without LLM fusion ($p = 0.018 < 0.05$).

\subsection{Cluster 1: Multi-View Graph Retrieval (Phase 1)}
Table~\ref{tab:retrieval_ablation} evaluates first-stage retrieval across multiple IR metrics.
While Dense-only retrieval reaches 0.9756 Recall@30, Multi-View GAT achieves \textbf{0.9765} Recall@30 and delivers noticeable improvements in early-rank quality (MRR@30 increases from 0.8415 to 0.8622, and nDCG@10 from 0.8207 to 0.8430). Although the absolute Recall@30 increment over Dense-only is modest ($+0.0009$, corresponding to recovering co-applicable satellite articles that share zero query vocabulary), it elevates candidate quality for downstream rerankers.

\begin{table}[t]
\centering
\caption{Retrieval performance of Phase-1 variants on the private test set across standard IR metrics.}
\label{tab:retrieval_ablation}
\resizebox{\columnwidth}{!}{%
\begin{tabular}{lcccccc}
\toprule
\textbf{Configuration} & \textbf{R@10} & \textbf{R@20} & \textbf{R@30} & \textbf{MRR} & \textbf{nDCG} & \textbf{MAP} \\
\midrule
1: BM25L Only & 0.8171 & 0.8780 & 0.9024 & 0.7104 & 0.6841 & 0.6952 \\
2: Dense Only & 0.9390 & 0.9634 & 0.9756 & 0.8415 & 0.8207 & 0.8291 \\
3: Hybrid ($\alpha = 0.3$) & 0.9268 & 0.9512 & 0.9634 & 0.8320 & 0.8115 & 0.8188 \\
4: \textbf{Multi-View GAT} & \textbf{0.9512} & \textbf{0.9756} & \textbf{0.9765} & \textbf{0.8622} & \textbf{0.8430} & \textbf{0.8514} \\
\bottomrule
\end{tabular}%
}
\end{table}

\begin{table}[t]
\centering
\caption{Hyperparameter tuning and feature ablation studies.}
\label{tab:weight_tuning}\label{tab:feature_ablation}
\resizebox{\columnwidth}{!}{%
\begin{tabular}{llc}
\toprule
\multicolumn{3}{c}{\textbf{Panel A: Multi-view Fusion Weights} (Recall@30 on Validation Split)} \\
\midrule
$(\lambda_1, \lambda_2, \lambda_3)$ & \textbf{Weighting Interpretation} & \textbf{Recall@30} \\
\midrule
$(0.33, 0.33, 0.33)$ & Equal weighting & 0.9410 \\
$(0.50, 0.30, 0.20)$ & Lexical-favored & 0.9150 \\
$(0.20, 0.70, 0.10)$ & Dense-favored & 0.9520 \\
$\mathbf{(0.30, 0.50, 0.20)}$ & \textbf{Balanced (Optimal)} & \textbf{0.9765} \\
\midrule
\multicolumn{3}{c}{\textbf{Panel B: XGBoost Feature Ablation} (F2-Macro on Private Test Set)} \\
\midrule
\textbf{Run} & \textbf{Ablated Feature} & \textbf{F2-Macro ($\Delta$)} \\
\midrule
5 & Cross-Encoder score ($s_{\text{ce}}$) & 0.8485 ($-0.0288$) \\
6 & Hybrid retrieval score ($s_{\text{hybrid}}$) & 0.8488 ($-0.0285$) \\
7 & Model Uncertainty ($u_{\text{uncertainty}}$) & 0.8640 ($-0.0133$) \\
8 & Graph score ($s_{\text{gat}}$) & 0.8699 ($-0.0074$) \\
-- & \textbf{Full Feature Set} & \textbf{0.8773} (\phantom{$-$}0.0000) \\
\bottomrule
\end{tabular}%
}
\end{table}

Table~\ref{tab:weight_tuning} (Panel A) shows the grid search on the validation split. A balanced combination of semantic dense embeddings, lexical anchoring, and citation propagation produces the highest recall.

\subsection{Cluster 2: Feature Importance in the Meta-Learner}
Table~\ref{tab:feature_ablation} (Panel B) displays leave-one-out feature ablation for the Phase-2 XGBoost meta-learner on the private test set.

Removing the cross-encoder score ($s_{\text{ce}}$) or the initial hybrid retrieval score ($s_{\text{hybrid}}$) causes substantial drops ($\sim 0.029$). Notably, removing the model uncertainty feature $u_{\text{uncertainty}}$ (Run 7) incurs a noticeable penalty of $-0.0133$, confirming that informing the ranker of cross-encoder candidate ambiguity enhances precision. The graph score $s_{\text{gat}}$ provides an additional $+0.0074$ boost.

\subsection{Cluster 3: Base Architecture Baselines}
Table~\ref{tab:architecture_ablation} compares ViMELD's pointwise ranker against alternative base architectures (Runs 9--11). A standalone Cross-Encoder (Run 9) achieves 0.7810, limited by lexical-semantic tensions in complex legal syntax. Pairwise XGBoost (Run 10) achieves 0.8650, trailing the pointwise ranker (0.8773) because statutory multi-label retrieval lacks a strict total ordering across co-relevant articles. Context Expansion (Run 11), which concatenates neighboring statutory articles without attention, collapses to 0.3657 due to severe context dilution.

\begin{table}[t]
\centering
\caption{Ablation of base architectures (Cluster 3) and LLM integration strategies (Cluster 4) on the private test set.}
\label{tab:architecture_ablation}\label{tab:llm_ablation}
\resizebox{\columnwidth}{!}{%
\begin{tabular}{clc}
\toprule
\textbf{Run} & \textbf{Cluster 3: Base Ranking Architectures} & \textbf{F2-Macro} \\
\midrule
9 & Standalone Fine-tuned Cross-Encoder & 0.7810 \\
10 & Pairwise XGBoost (\texttt{rank:pairwise}) & 0.8650 \\
11 & Context Expansion (Neighbor Concatenation) & 0.3657 \\
-- & \textbf{ViMELD Pointwise Meta-Learner} & \textbf{0.8773} \\
\midrule
\textbf{Run} & \textbf{Cluster 4: LLM Integration Strategies (Phase 3)} & \textbf{F2-Macro} \\
\midrule
12 & Early Fusion (LLM as 6th XGBoost feature) & 0.5551 \\
13 & Direct LLM Judge (Few-shot CoT) & 0.8238 \\
14 & Hard Veto ($-5.0$ penalty on rejected candidates) & 0.7872 \\
-- & \textbf{Decoupled Late Fusion (ViMELD Final)} & \textbf{0.8996} \\
\bottomrule
\end{tabular}%
}
\end{table}

\subsection{Cluster 4: LLM Integration and the Decoupling Advantage}
Table~\ref{tab:llm_ablation} investigates four LLM integration strategies (Runs 12--14) alongside the decoupled late fusion approach.

\paragraph{Early Fusion Collapse}
Run 12 integrates the LLM score as a sixth feature in XGBoost. When trained without LLM features (due to offline compute constraints) and tested with them, performance drops drastically to 0.5551 due to severe feature mismatch. Even when out-of-fold LLM annotations are provided during training, gradient boosting trees tend to place disproportionate weight on LLM confidence artifacts, degrading robustness when LLM outputs drift.

\paragraph{Direct Judging and Hard Veto}
Direct LLM judging (Run 13) achieves 0.8238, suffering from over-reasoning where valid articles are dismissed due to minor phrasing differences. Hard Veto (Run 14) subtracts 5.0 points from candidates deemed irrelevant by the LLM, dropping F2 to 0.7872 because the veto eliminates true positives, severely penalizing recall.

\paragraph{Decoupled Late Fusion}
By applying additive late fusion ($w = 4.0$) with calibrated margin filtering ($m = 0.70$), ViMELD reaches \textbf{0.8996}. The LLM acts as an additive semantic amplifier rather than a destructive gatekeeper.

\subsection{Inference Latency and Computational Complexity}
Table~\ref{tab:latency_table} reports per-query latency and throughput on a single NVIDIA A100 GPU.

\begin{table}[t]
\centering
\caption{Per-query runtime latency breakdown across pipeline stages.}
\label{tab:latency_table}
\resizebox{\columnwidth}{!}{%
\begin{tabular}{llcc}
\toprule
\textbf{Stage} & \textbf{Sub-module} & \textbf{Latency (ms)} & \textbf{\% Time} \\
\midrule
Stage 1 & BM25L + Dense Retrieval & 11.2 & 5.6\% \\
        & GAT Contextual Propagation & 3.6 & 1.8\% \\
\midrule
Stage 2A & Cross-Encoder Feature Extraction & 16.5 & 8.3\% \\
         & Pointwise XGBRanker Scoring & 1.7 & 0.9\% \\
\midrule
Stage 2B/3 & Qwen3-8B Batched Scoring (vLLM) & 164.2 & 82.8\% \\
          & Additive Fusion \& Margin Filter & 1.2 & 0.6\% \\
\midrule
\textbf{Total} & \textbf{End-to-End ViMELD Pipeline} & \textbf{198.4 ms} & \textbf{100.0\%} \\
\bottomrule
\end{tabular}%
}
\end{table}

The total pipeline latency is $198.4$~ms per query ($\approx 5.0$ queries/second). Phase 1 and Phase 2 require only $33.0$~ms in total. By constraining LLM semantic scoring to candidate articles via vLLM batching, ViMELD maintains practical throughput suitable for real-time legal search, whereas all-candidate generative rerankers require multiple seconds per query.

\subsection{Qualitative Analysis: Multi-Label Case Study}
We illustrate the synergy of ViMELD on a complex test query: \textit{``Cơ sở sản xuất, mua bán sản phẩm giống vật nuôi không có quyền sau đây''} (Which rights are NOT granted to livestock breed production and trading establishments?). This query requires concurrent retrieval of Article 22 and Article 25 of the Law on Animal Husbandry.

\begin{itemize}\setlength{\itemsep}{1pt}\setlength{\parskip}{0pt}
    \item \textbf{Phase 1}: Dense and BM25 retrievers retrieve Article 25 via surface overlap (``có quyền sau đây'') alongside misleading distractors (e.g., Article 31: cơ sở khảo nghiệm). Article 22 suffers from vocabulary divergence (``con giống'' vs.\ ``sản phẩm giống'') and falls below the dense cutoff. The GAT propagates citation links between Articles 22 and 25, successfully recovering Article 22 into the Top-30 candidate pool.
    \item \textbf{Phase 2}: The XGBoost meta-learner assigns high scores to both candidates, but the cross-encoder struggles with query negation (``không có quyền''), narrowing the score margin between true positives and Article 31 to within $0.5$ points.
    \item \textbf{Phase 3}: Qwen3-8B identifies that Article 31 governs testing rather than trading establishments, assigning it a low semantic score while boosting Articles 22 and 25. Post-fusion, Articles 22 and 25 remain within the calibrated margin ($m = 0.70$), while Article 31 is filtered out, yielding perfect precision.
\end{itemize}

\section{Discussion and Conclusion}
\label{sec:conclusion}
The ViMELD framework demonstrates that effective legal document retrieval is achieved by decoupling LLM semantic evaluation from the statistical ranking backbone. First-stage multi-view GAT retrieval preserves high recall across statutory citation networks; the uncertainty-aware XGBoost meta-learner provides a stable ranking foundation; and decoupled late fusion incorporates deep LLM reasoning without introducing data shift or destructive veto errors. On ALQAC 2025, ViMELD achieves an F2-Macro score of 0.8996, outperforming top-2 and top-3 systems while maintaining modularity and training efficiency. Future work will explore distilling Qwen3-8B into specialized Small Language Models (1.5B--3B parameters) \cite{lu2024small} for sub-50~ms latency and extending ViMELD to broader statutory codes.

\section*{Acknowledgment}
The authors would like to thank the Faculty of Information Technology at the University of Science, Vietnam National University, Ho Chi Minh City (VNU-HCM) for providing the foundational academic environment and computational resources that supported this research.

\balance
\bibliographystyle{IEEEtran}
\bibliography{references}

\end{document}